\documentclass[runningheads]{llncs}
\usepackage[T1]{fontenc}
\usepackage{amsmath}
\usepackage{newtxtext}
\usepackage[varvw]{newtxmath}
\usepackage{graphicx}
\usepackage{enumitem}
\usepackage{csquotes}
\usepackage{todonotes}
\usepackage{multicol}
\usepackage{siunitx}
\usepackage[utf8]{inputenc}
\usepackage{textcomp}
\usepackage{newunicodechar}
\usepackage{bbding}
\usepackage{url}
\newunicodechar{−}{\textminus}

\usepackage{orcidlink}
\renewcommand{\orcidID}[1]{\orcidlink{#1}}

\begin{document}

\title{Numerical Optimization of Natural Laminar Flow Airfoils for Sailplanes}
\author{Ferdinand Elsner\inst{1,2}\textsuperscript{(\Envelope)}\orcidID{0009-0006-8530-0353} \and
Davide Gatti\inst{1}\orcidID{0000-0002-8178-9626}}
\authorrunning{F. Elsner and D. Gatti}
\institute{Institut für Strömungsmechanik, KIT Campus Süd, Kaiserstr. 10,
Geb. 10.23, 76131~Karlsruhe, Germany\\
\email{ferdinand.elsner@kit.edu} \and
Akaflieg am KIT, KIT Campus Süd, Kaiserstr. 12,
Geb. 10.91, 76131 Karlsruhe, Germany
}
\maketitle              %
\begin{abstract}
The performance of gliders depends heavily on the aerodynamic efficiency of their main wing airfoils.
Despite the increasing use of numerical optimization, the design of modern glider airfoils still relies on numerous implicit assumptions and on the designer's experience to weigh competing requirements.
The optimization framework proposed in the present work aims to make all constraints explicit.
This code is being developed primarily for the glider prototype ``AK-11'' by Akaflieg Karlsruhe.
The AK-11 features a double-flap natural laminar flow (NLF) airfoil on its main wing, utilizing flaps on both
the leading and trailing edges---a configuration that has never been flown on a glider.
Accordingly, the design process explicitly incorporates the complexities of this novel airfoil type.
The proposed optimizer allows for the optimization with realistic weather scenarios and features a multi-objective optimization, making ex post selection of the best airfoil with a known fitness landscape possible.
Additionally, the latest results on the influence of turbulence on glider performance are taken into account.
In validation runs on conventional trailing-edge-flap airfoils, the framework produces airfoils that dominate the airfoil of the latest prototype of Akaflieg Karlsruhe in a representative competition scenario, while being more robust against insect contamination and exhibiting gentler stall characteristics.

\end{abstract}
\newcommand{\symentry}[2]{%
  \noindent\hangindent=5.6em\hangafter=1
  \makebox[5.4em][l]{#1}#2\par}

\section{Introduction and related work}
The aerodynamic quality of the main wing airfoil is a crucial factor in the success of modern racing sailplanes in competition flight.
The drag in cruise flight is dominated by airfoil drag \cite{boermansSAILPLANEFUSELAGEWINGFUSELAGE1997} and competition flight itself is dominated by the cruise flight phase \cite{maughmerDesignNewRacing2017}.
Thus, maximizing airfoil performance was always a primary focus in soaring research.
Advancements in fiber-reinforced plastics manufacturing and ideas such as camber changing trailing edge (TE) flaps \cite{Boermans_1997_DU89Design}, morphing wings \cite{achleitnerAerodynamicDesignPerformance2025} and camber changing leading edge (LE) flaps \cite{dlf_patent} opened up a very wide design space.

The traditional design process relies on inverse design, where the desired pressure distribution is used to compute the corresponding airfoil shape relying on tools that combine potential and boundary layer theory, such as XFOIL \cite{drelaXFOILAnalysisDesign1989a}.
The wider the design space gets, the harder it is to manually explore it as a human designer and to fulfill all desired design goals at the same time.

For this reason, attempts were made during the last decades \cite{hicksWingDesignNumerical1978} to design and optimize airfoils numerically; recently, Sudhi et al.~\cite{sudhiMultiObjectiveOptimizationDualMode} applied the Non-dominated Sorting Genetic Algorithm II (NSGA-II) to sailplane airfoils, minimizing averaged cruise and climb drag coefficients.
 To the authors' knowledge, the most comprehensive and competitive  approach in airfoil design for  glider aerodynamics   was the one by Achleitner \cite{achleitnerAerodynamicDesignPerformance2025}, who formulated the design task as an optimization problem.
His approach, however, still relies on implicit assumptions, e.g., a priori chosen weights of the objective function, and on user input to refine final details of the optimized results.

During the preliminary design phase of the glider project \enquote{AK-11} by Akaflieg Karlsruhe, which features the combined leading and trailing edge flap design patented by Achleitner \cite{dlf_patent}, the decision was made to develop a new optimizer, which builds on Achleitner's ideas \cite{achleitnerAerodynamicDesignPerformance2025} while trying to overcome some of the mentioned drawbacks.

The result is a fully automated optimization procedure developed as computer code, which attempts to expose all assumptions required during the optimization process, i.e., to make such assumptions explicit.
Furthermore, it utilizes weather models for performance assessment \cite{maughmerDesignNewRacing2017}, takes into account the latest results concerning the influence of transient inflow conditions \cite{deckNaturalLaminarFlow2026} and aims to produce ready-to-use airfoils, without the need for further fine tuning.
Moreover, rather than weighing design goals in advance, it presents the user with a Pareto front in cross-country speed (clean and contaminated) and stall behavior, from which the most suitable option can be selected ex post.

The paper is structured as follows:
Section~\ref{ch:foil_perf_pred} describes the assessment of airfoil performance, including the flow solver, the treatment of atmospheric turbulence, and the construction of envelope polars.
Section~\ref{ch:acft_perf_pred} translates these polars into sailplane cross-country performance.
The airfoil parametrization is introduced in Sect.~\ref{ch:parametrization}, and the optimization methodology in Sect.~\ref{ch:opt}.
Section~\ref{ch:results} presents validation results for trailing-edge-flap airfoils and the current status of the double-flap configuration, before Sect.~\ref{ch:conclusion} concludes.

\section{Airfoil performance assessment}
\label{ch:foil_perf_pred}
This section describes the calculation of polars for each candidate airfoil under realistic inflow conditions.
These polars form the input for the sailplane performance prediction in Sect.~\ref{ch:acft_perf_pred}.
\subsection{XFOIL}
XFOIL by Mark Drela and Harold Youngren \cite{drelaXFOILAnalysisDesign1989a} is a well-established tool for the analysis and design of airfoils at low Reynolds and Mach numbers.
It computes airfoil polars of high quality at very low computational cost.
One of its well-known limitations is poor accuracy near $c_{\mathrm{l,\max}}$ where the aerodynamics of stall is not captured reliably.

To improve the accuracy at high angles of attack, a custom implementation of the code \enquote{FlexFoil}~\cite{flexfoil2026}, which is itself a Rust--Python port of the original XFOIL code, was used.
It was modified to use the $G$-$\beta$-locus constants and modified shear lag model as proposed by van Rooij \cite{timmerSummaryDelftUniversity2003} and implemented by Achleitner \cite{achleitnerAerodynamicDesignPerformance2025} into XFOIL.
Benchmarks against legacy XFOIL and Achleitner's solver showed the custom solver to be faithful to the latter and considerably faster.
\textbf{Assumption:}
\emph{Even if the 2D solver suffers from quantitative biases, e.g., underprediction of drag, it ranks the candidates in the correct order.
The optimum is discovered regardless of quantitative errors.}

\subsection{Influence of Turbulence}
The influence of atmospheric turbulence on aircraft and airfoils is an area of active research.
Especially the influence of small-scale turbulent structures on the laminar-turbulent transition has been identified as a major factor to be considered.
With the methods used in the present work, their influence is being taken into account by choosing the appropriate value of $N_{\mathrm{crit}} = 9$, following the argumentation of Drela \cite{drelaXFOILAnalysisDesign1989a}.
The influence of larger turbulent eddies of the order of magnitude of the chord length $c$ or larger has not received the same attention in the field of glider aerodynamics.
Recent free flight measurements by Deck and Würz \cite{deckNaturalLaminarFlow2026,deckInfluenceTurbulenceLaminarturbulent2025} have shown that the influence of these eddies must not be neglected.
Their main effect is a transient deviation $\alpha'(t)$ of the instantaneous
angle of attack from its mean $\bar{\alpha}$.

Because of the nonlinearity of
the drag polar at the corners of the laminar bucket,
$\overline{c_\mathrm{d}(\alpha(t))} \neq c_\mathrm{d}(\bar{\alpha})$ in general,
so steady polars misjudge real-world performance.
Airfoils that are optimal for steady inflow conditions may thus be outperformed significantly by airfoils that are more robust to these transient excursions of the laminar bucket but have a higher $c_{\mathrm{d},\min}$.

A normal distribution was fitted to the data by Deck and Würz.
The \enquote{severe} case was picked to ensure robust airfoil behavior under all possible conditions, also considering the fact that the data were recorded in central Europe under the corresponding moderate meteorological conditions.
The resulting standard deviation of the fitted normal distribution is $\sigma = 1^\circ$.

The solvers used are only able to calculate airfoil performance under steady
inflow. The time average is therefore replaced by an ensemble average over the
fitted normal distribution $p(\alpha')$, yielding the \enquote{Deck-averaged polars}:
\begin{equation}
    \overline{(\cdot)}\big(\bar{\alpha}\big)
    = \frac{1}{T}\int_0^T (\cdot)\big(\alpha(t)\big)\,\mathrm{d}t
    \approx \int_{-\infty}^{\infty} (\cdot)\big(\bar{\alpha} + \alpha'\big)\,
      p(\alpha')\,\mathrm{d}\alpha'.
    \label{eq:averaging_operator}
\end{equation}

It is applied likewise to all polar components ($c_\mathrm{l}, c_\mathrm{d}, c_\mathrm{m}$) to yield the Deck-averaged polars entering the flight polar calculation of Sect.~\ref{ch:acft_perf_pred}.
\textbf{Assumption:}
\emph{Deck-averaging and the selected $N_{\mathrm{crit}}$ accurately reflect conditions typical of sailplane competitions.
The influence of medium size eddies is neglected.}

\subsection{Envelope polars}
For single element airfoils without camber changing flaps or similar devices,
there exists a single drag polar.
For airfoils with camber changing leading or trailing edge flaps, each flap setting has its own respective set of polars, which is optimal only for a part of the $c_\mathrm{l}$-spectrum.
An envelope polar can be built from these polars, which is comprised of the \enquote{best} setting for each $c_\mathrm{l}$.
The polars of each flap setting are computed and Deck-averaged; the envelope
then selects the setting with the lowest $c_\mathrm{d}$ for each $c_\mathrm{l}$,
subject to a monotonically increasing flap angle with $c_\mathrm{l}$.

\subsection{Established metrics}
Single scalar metrics, such as the best glide ratio, only partially capture an airfoil's performance and can drive numerical optimization to unexpected results.
The full polars must therefore be assessed.
The targets during the design of such airfoils include the minimization
of the drag coefficient $c_{\mathrm{d}}(c_{\mathrm{l}})$ over a wide
range of $c_{\mathrm{l}}$, the maximization of $c_{\mathrm{l},\max}$,
benign stall characteristics, i.e.\ no steep decrease in
$c_{\mathrm{l}}(\alpha)$ beyond $c_{\mathrm{l},\max}$, low absolute
airfoil moments $c_{\mathrm{m}}$, and the minimization of the effects of insect or rain contamination on the previous quantities.
A dedicated metric for stall characteristics is introduced in Sect.~\ref{ch:stall}.
Since airfoil-only metrics are hard to ground in reality, each airfoil is evaluated on a representative test aircraft.
Performance benchmarking close to real world performance is a well-established process in gliders \cite{thomasFundamentalsSailplaneDesign1999,maughmerDesignNewRacing2017}.

\section{Sailplane Performance Prediction}
This section explains the calculation of the performance of a sailplane under realistic conditions using the polar data from the previous section.
\label{ch:acft_perf_pred}

\subsection{Flight mechanical model}
A drag polar can be determined for an airfoil and an aircraft.
In addition to airfoil drag $C_{\mathrm{D,a}}$, the aircraft drag is decomposed into induced drag $C_{\mathrm{D,i}}$ and residual drag $C_{\mathrm{D,r}}$.
The induced drag is calculated analytically via
\begin{equation}
    C_{\mathrm{D,i}}=\frac{C_{\mathrm{L}}^2}{\pi \Lambda}
    \label{eq:induced}
\end{equation}
with an implied Oswald factor of 1.
The residual drag area is held constant, nondimensionalized with the respective wing area, and fitted to flight-test data of the Schleicher ASG~29 (single-seater) and ASG~32 (double-seater), with airfoil drag evaluated at the mean chord using DU 89-134/14 polars \cite{Boermans_1997_DU89Design} (a close substitute for the unavailable updated ASG~32 airfoil).
Despite the model's simplicity, the fits are surprisingly good; since the model is equally wrong for all candidates, it does not bias the search.
For wing sizing, $c_{\mathrm{l,\max}}$ is evaluated at constant lift force and $v_\infty$, i.e.\ constant $Re\,c_\mathrm{l}$ (XFOIL type 3); for drag evaluation, constant lift and chord, i.e.\ constant $Re\sqrt{c_\mathrm{l}}$, is used (XFOIL type 2).

Two polars are derived:
the straight-flight polar and the circling polar.
Both polars are calculated from the Deck-averaged envelope polars from Sect.~\ref{ch:foil_perf_pred}. 
The construction of the straight flight polar from the drag polar is straightforward (cf.\ Thomas~\cite{thomasFundamentalsSailplaneDesign1999}):
\begin{equation}
    v_{\mathrm{s}} = \frac{C_\mathrm{D}}{C_\mathrm{L}} \sqrt{\frac{2}{\rho} \cdot \frac{W}{S} \cdot \frac{1}{C_\mathrm{L}}} = \frac{C_\mathrm{D}}{C_\mathrm{L}^{3/2}} \sqrt{\frac{2W}{\rho S}}
\end{equation}
The circling polar requires additional consideration of the bank angle (cf. Thomas~\cite{thomasFundamentalsSailplaneDesign1999}, Eqs.~87--88):
\begin{equation}
    v_{\mathrm{sc}} = C_\mathrm{D} C_\mathrm{L}^{-3/2} \sqrt{\frac{2}{\rho} \cdot \frac{W}{S}} \left[ 1 - \left( \frac{2}{\rho} \cdot \frac{W}{S} \cdot \frac{1}{r g C_\mathrm{L}} \right)^2 \right]^{-3/4}
\end{equation}
At fixed turning radius $r$, the bank angle is determined by the choice of $C_\mathrm{L}$ through $\sin\phi = \frac{2W}{\rho S r g C_\mathrm{L}}$~\cite{thomasFundamentalsSailplaneDesign1999}.
The remaining degree of freedom is resolved numerically by searching $C_\mathrm{L}$ for the minimum sink rate at each radius, yielding the circling polar.
\textbf{Assumption:}
\emph{Residual and induced drag components are treated as independent of the specific airfoil geometry.
An airfoil optimized for a single reference chord length remains optimal for a real wing with varying chord lengths (tapered wing).}

\subsection{Cross-Country Speed Model}
The crucial parameter that decides whether a sailplane is successful in competition and record flights is the average speed over the full flight.
Two flight regimes with fundamentally different aerodynamic demands alternate: circling tightly in the thermal core to maximize climb, and cruising well above best-L/D speed between thermals.

From this arises an optimization problem which can be solved analytically:
\begin{equation}
    \frac{\mathrm{d}v_{\mathrm{s}}}{\mathrm{d}v_{\mathrm{gl}}} \cdot v_{\mathrm{gl}} = v_{\mathrm{s}} + v_{\mathrm{met}} + v_{\mathrm{c}}
\end{equation}
The left-hand side follows from the straight-flight polar with the aircraft glide speed $v_{\mathrm{gl}}$ and the sink rate relative to the air mass $v_{\mathrm{s}}$.
The right-hand side additionally features $v_{\mathrm{met}}$, the meteorological sink rate during interthermals, and $v_{\mathrm{c}}$ the climb rate in the thermal.

The term $v_{\mathrm{c}}$ can be further broken down into $v_\mathrm{c} = v_\mathrm{T} - v_\mathrm{sc}$
where $v_\mathrm{T}$ stands for the flow speed of the updraft and $v_\mathrm{sc}$ the aircraft sink speed with respect to the surrounding air mass during the climbing phase.
While $v_\mathrm{sc}$ depends only on the aircraft, $v_\mathrm{c}$ additionally depends on the thermal, time, and the aircraft's position within it.
Finding the best available thermal is regarded as identical for all aircraft;
thermals are therefore modeled as axially symmetric, constant in time and
altitude, and always reachable, following Maughmer et al.~\cite{maughmerDesignNewRacing2017}.
Since the circling sink rate grows with decreasing radius while thermal
strength decays outward, $v_\mathrm{c}(r)$ is maximized numerically~\cite{thomasFundamentalsSailplaneDesign1999}.
Performance is condensed into a scalar via the representative competition
flight of Maughmer et al., fitted to empirical competition data. It features
climbing in thermals by circling in different thermal types, interthermal
cruising, straight flight without altitude gain, and climbing straight flight.
The final glide phase (EA) could not be reconstructed from the paper and is therefore omitted; its original share of 2\,\% is small, and the remaining shares are renormalized accordingly.
The cross-country speed is computed as the distance-weighted harmonic mean over the average speeds of the segments.
The mix is kept fixed for all airfoil candidates, so that it does not bias the comparison.
\textbf{Assumption:}
\emph{The weather model accurately reflects conditions typical of sailplane competitions.}

\section{Airfoil parametrization}
\label{ch:parametrization}

\begin{figure}
    \centering
    \includegraphics[width=1.0\linewidth]{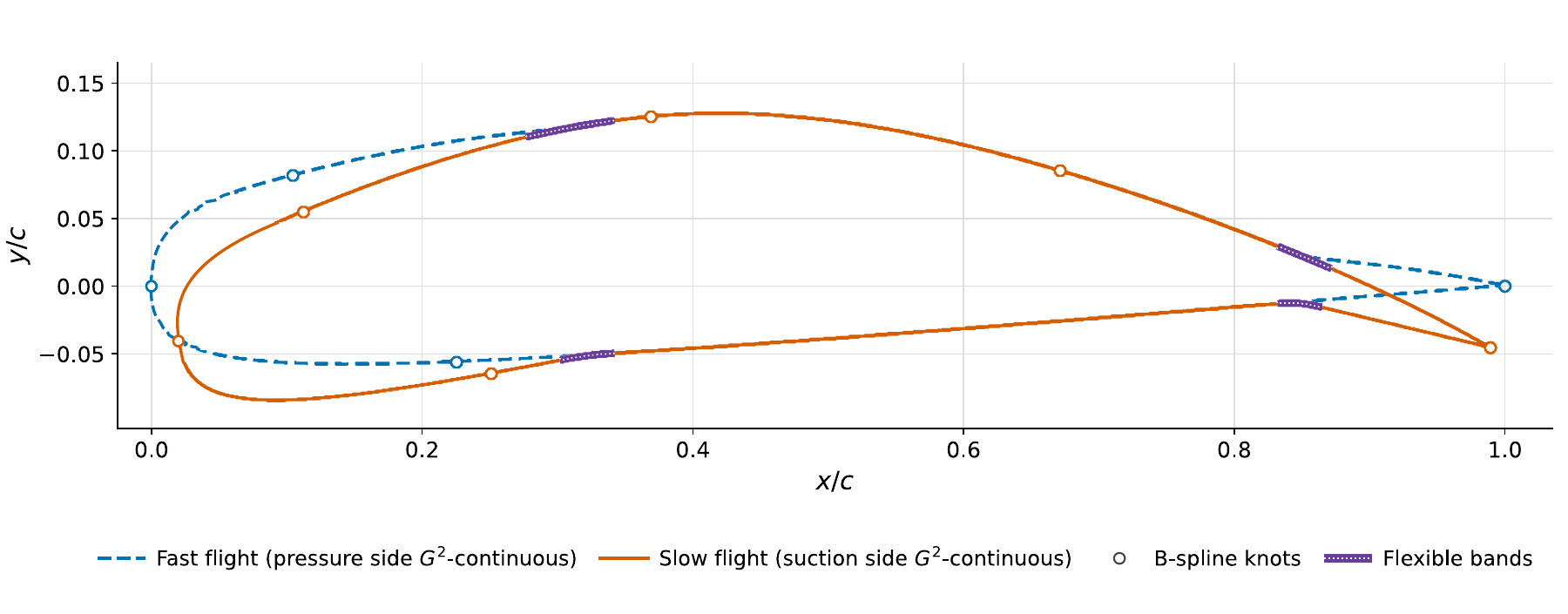}
    \caption{Schematic diagram of the parametrization in both $G^2$-continuous positions.}
    \label{fig:param}
\end{figure}
The airfoil parametrization follows the approach introduced by Boermans \cite{Boermans_1997_DU89Design} and adapted for leading edge flaps by Achleitner \cite{dlf_patent}.
The airfoil is parametrized in a way that allows it to be $G^2$-continuous at the pressure or suction side in different situations.
In low angle of attack straight flight, the stress on the pressure side boundary layer is much higher than on the suction side.
This is true vice versa for the suction side in high angle of attack circling flight.
The airfoil flaps can be designed in a way that allows the pressure and suction side to be $G^2$-continuous at different flap angles (see Fig.~\ref{fig:param}).
The angle difference between these two angles of continuity is called the design deflection angle of this flap.
The upper and lower airfoil surfaces are represented by separate cubic B-splines.
The coordinates of selected control points are included in the optimization, while the leading- and trailing-edge control points remain fixed.
Additional scalar design variables describe both flap hinge positions, both flap design deflections, and the forced lower-surface transition location, all bounded to physically reasonable intervals.

The flap hinge of the LE-flap of the AK-11 is supposed to be in the suction side contour, thus it is placed there also in optimization.
The flap hinge of the TE-flap is placed in the middle of the suction and pressure side contour.
The kinks at the hinge are smoothed out by flexible connectors that mimic the flexible zones on real glider wings.
Outside these short connector bands, both flaps rotate rigidly about their hinges; positive aerodynamic deflection is defined downward for both.

Since the independent upper and lower surfaces represent two smooth operating states per flap, $G^2$-continuous reference configurations are used: at $\delta = 0$ the lower surface remains uncut, at $\delta = \delta^{d}$ the upper surface remains uncut, and all other operating positions employ the $G^1$ connector on the respective non-smooth side.

Geometric feasibility is enforced through prescribed minimum-thickness requirements and leading-edge contour constraints.
Following the empirical correlation by Timmer and van Rooij~\cite{timmerSummaryDelftUniversity2003}, a point at $x/c = 0.0125$, $y/c = 0.018$ must lie inside the airfoil.
Further validity checks detect non-finite coordinates, insufficient coordinate counts, and negative local thickness.
These requirements are expressed as inequality constraints $g_i\leq 0$ and handled by NSGA-II through feasibility-based selection, favouring feasible candidates and using constraint violations to rank infeasible candidates.

\textbf{Assumption:}
\emph{The B-Spline formulation offers sufficient degrees of freedom to represent the global optimum without geometric restrictions.}

\section{Optimization Methodology}
\label{ch:opt}
The optimization utilizes three objectives: the cross-country speed with
clean and with contaminated wing, and the viciousness (Sect.~\ref{ch:stall}).

Instead of a priori weighting, NSGA-II~\cite{debFastElitistMultiobjective2002} generates a Pareto front, from which the compromise between speed, robustness, and safety is selected a posteriori.
\subsection{Wing sizing}
\label{ch:sizing}
The wing is sized according to the Certification Specification by the European Union Aviation Safety Agency (EASA) for sailplanes CS-22 \cite{CS22Amendment32021}.
It requires the stall speed of the fully loaded aircraft not to exceed $\qty{90}{\kilo\metre\per\hour}$.
The wing has a span of $\qty{20}{\meter}$, is assumed to be rectangular at constant angle of attack and is scaled such that the minimum wing area satisfying the stall-speed limit is used.
The flap is set $5^\circ$ beyond the $G^2$-continuous suction-side position.
For sizing, the unaveraged polars are used: certification flights for determining the landing configuration stall speed $v_{\mathrm{s},0}$ are flown in very calm conditions, so transient averaging would not reflect the certification scenario.
The used $c_{\mathrm{l},\max}$ is not the global $c_{\mathrm{l},\max}$, but the first local maximum in $c_\mathrm{l}(\alpha)$.
Airfoils with nonmonotonic $c_\mathrm{l}(\alpha)$ are thus physically penalized:
beyond the first local maximum, a sub-stall increase in angle of attack yields a loss in lift, which is undesirable in circling flight.
Since the absolute thickness $t_{\mathrm{abs}} = (t/c)\,c_{\mathrm{mean}}$ scales with the mean chord and hence with the wing area, a thin airfoil may fail the structural minimum-thickness requirement of the AK-11; in that case the wing area is increased until the requirement is met.
This imposes a physically justified penalty on airfoils of low relative thickness.
\textbf{Assumption:}
\emph{Take-off mass (TOM), kinematic viscosity, air density, wingspan, stall speed and maximum allowed absolute airfoil thickness meet conditions in competition and are held constant.}

\subsection{Stall}
\label{ch:stall}
For quantifying stall behavior the weighted post-stall decrease in $c_\mathrm{l}$ is integrated.
If the solver fails to converge beyond $c_{\mathrm{l},\max}$, a linear drop to
$\tfrac{2}{3}\,c_{\mathrm{l},\max}$ at $\alpha_{c_{\mathrm{l},\max}} + 4^\circ$ is assumed
for the evaluation of Eq.~\eqref{eq:stall_metric}, penalizing such airfoils
conservatively.
This metric is called \enquote{viciousness} in the following.
For airfoils with multiple flap settings, the viciousness is a weighted mean with priority towards the near stall flap settings.
\begin{equation}
\label{eq:stall_metric}
\mathcal{S} = \int_{\alpha_{c_{\mathrm{l,\max}}}}^{\alpha_{c_{\mathrm{l},\max}}+\Delta\alpha}
    \big(c_\mathrm{l}(\alpha_{c_{\mathrm{l},\max}}) - c_\mathrm{l}(\alpha)\big)
    \left(1 - \frac{\alpha - \alpha_{c_{\mathrm{l},\max}}}{\Delta\alpha}\right)
    \mathrm{d}\alpha,
    \qquad \Delta\alpha = 4^\circ
\end{equation}
\subsection{Cross-country optimization}
The objectives for the clean and dirty wing are the respective cross-country speeds computed as described in Sect.~\ref{ch:acft_perf_pred} with Deck-averaged polar data on a wing sized according to Sect.~\ref{ch:sizing}.
For the clean case, transition on the suction side is governed entirely by the $\mathrm{e}^N$-criterion, whereas on the pressure side it can occur naturally, by the $\mathrm{e}^N$-criterion, or be forced at the location given in the design vector.
The flap schedule is optimized as described in Sect.~\ref{ch:foil_perf_pred}.
For the dirty case, transition is forced at $x/c = 0.05$ on both surfaces.
The flap schedule is not re-optimized independently but taken from the clean run; it is assumed that flap scheduling is set for the clean aircraft and cannot realistically be adjusted to account for insect contamination.
\textbf{Assumption:}
\emph{Insect contamination is adequately modeled by forcing boundary layer transition at $x_{\mathrm{tr}}/c = 5\,\%$.}

\subsection{Optimization algorithm and hyperparameter tuning}
The optimization algorithm NSGA-II by Deb et al. \cite{debFastElitistMultiobjective2002} was selected because of its robustness on difficult fitness landscapes, which are typical for airfoil optimization.
During optimization, the number of computed flap settings per candidate is dynamically reduced during the early phase to accelerate convergence, and increased in the final phase to fully resolve the envelope polars.

Since tuning requires many full optimization runs, it was performed on the \enquote{NeuralFoil} surrogate model by Sharpe and Hansman \cite{sharpeNeuralFoilAirfoilAerodynamics2025} within the available compute budget.
During the hyperparameter tuning, a search over parameters for mutation probabilities and extent of mutation, crossover behavior, flap refinement and their respective variation during the optimization run was performed.
The problem appears robust to these hyperparameter changes: the reached optima remain largely similar.
\textbf{Assumption:}
\emph{The NSGA-II algorithm effectively identifies global optima within the defined search space.}

\section{Results and Discussion}
\label{ch:results}

\begin{figure}[t]
    \centering
    \includegraphics[width=1.0\linewidth]{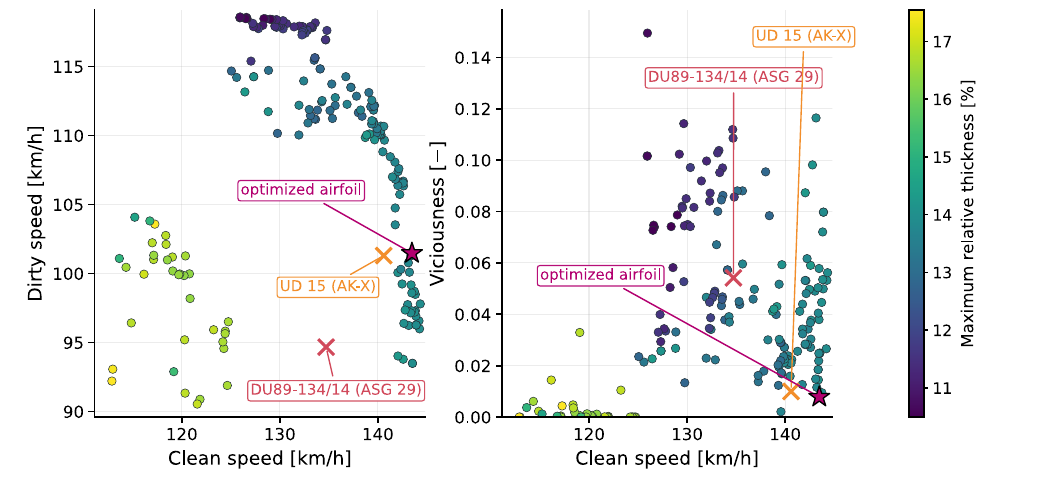}
    \caption{Optimization results for trailing-edge-flap airfoils: evaluated candidates and Pareto front in the three objectives, with DU 89-134/14 and UD 15 (AK-X) shown for reference.}
    \label{fig:te_opt}
\end{figure}

\begin{figure}[t]
    \centering
    \begin{minipage}[t]{0.49\linewidth}
        \vspace{0pt}
        \centering
        \includegraphics[width=\linewidth]{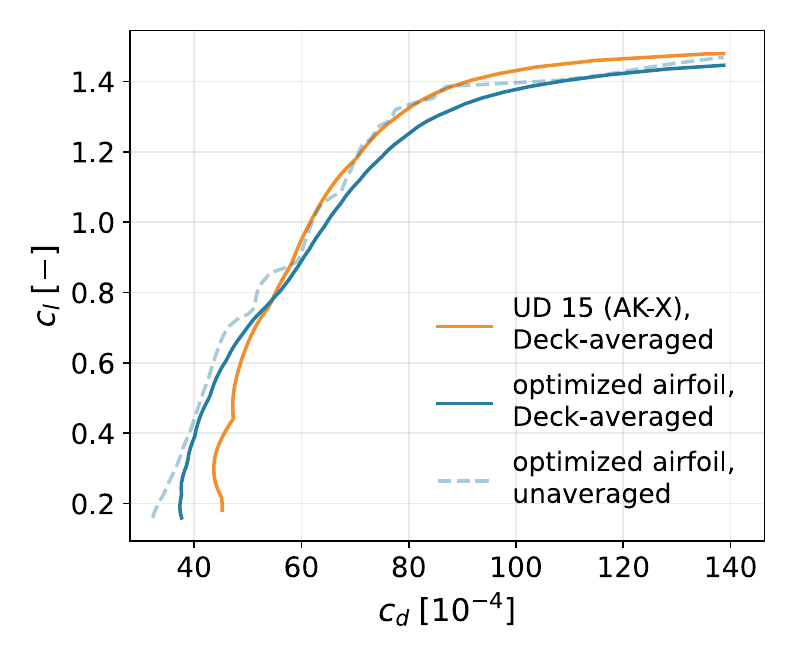}
        \caption{$c_\mathrm{l}$-$c_\mathrm{d}$ envelope polar of the optimized airfoil (marked in Fig.~\ref{fig:te_opt}) compared to the AK-X airfoil.}
        \label{fig:polar}
    \end{minipage}
    \hfill
    \begin{minipage}[t]{0.49\linewidth}
        \vspace{0pt}
        \centering
        \includegraphics[width=\linewidth]{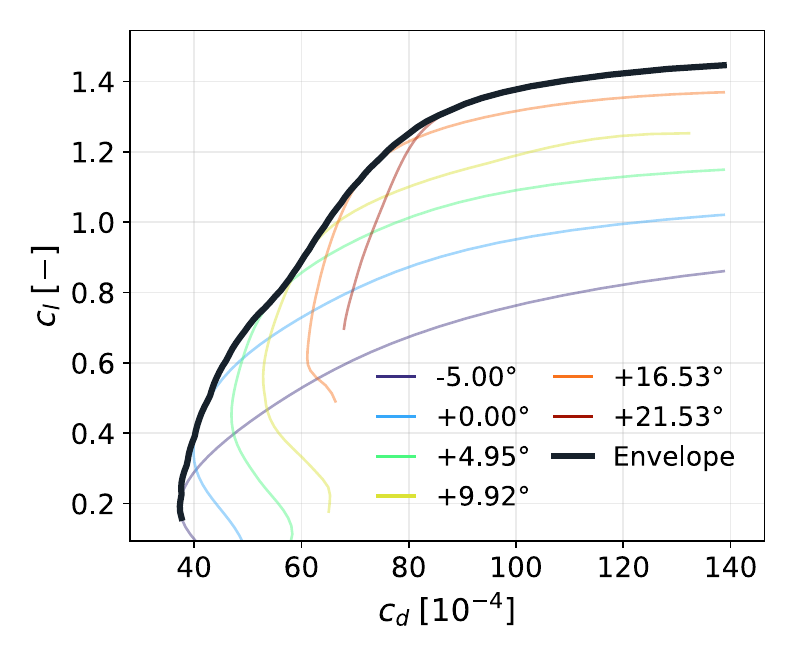}
        \caption{Composition of the envelope polar in Fig.~\ref{fig:polar} from selected flap polars.}
        \label{fig:polar2}
    \end{minipage}
\end{figure}

The results presented in the following are validation runs on more traditional trailing-edge-flap-only airfoils, which serve to validate the framework against established designs.
On the objectives used, the airfoil DU 89-134/14, used on many successful glider designs, is outperformed significantly (see Fig.~\ref{fig:te_opt}).
Even the airfoil of the much more recent AK-X (the AK-11 predecessor with traditional trailing-edge-only flap) lies behind the Pareto front and is thus dominated in all considered metrics.
The $c_\mathrm{l}$-$c_\mathrm{d}$ polar of the best airfoil in clean configuration, that has at least equal performance to the AK-X's airfoil in dirty configuration and viciousness, (marked in Fig.~\ref{fig:te_opt}) is plotted in Fig.~\ref{fig:polar}.
Its composition from individual flap polars is shown in Fig.~\ref{fig:polar2}.

Fully converged runs for the double-flap NLF configuration of the AK-11 are ongoing.
When the degrees of freedom for the TE hinge position and the TE design flap angle were released, the optimization collapsed.
The optimizer tends to shift the LE-hinge forward as much as possible and reduce the TE-design angle as much as allowed.
This is paradoxical, as the expected optimum lies at high TE design angles and rearward hinges; the authors suspect that the parametrization causes this behavior.
When their positions and values are locked in place, the optimized airfoils have very forward maximum relative thicknesses, which leads to poor performance.
A design that is varied by NSGA-II could become invalid if the design flap angle is increased or the hinge position is moved (in an aerodynamically beneficial way) and would therefore be discarded.
In the algorithm, this invalidity takes precedence over all objectives.
This creates an implicit pressure that drives the population toward \enquote{more traditional} airfoils.
\section{Conclusion}
\label{ch:conclusion}
An optimization for sailplane airfoils was presented that states its central design assumptions explicitly:
turbulence effects, weather models, solver usage, contamination, and stall behavior.
They are included as either constraints or embedded into the objective functions.
To the authors' knowledge, it is the first multi-objective airfoil optimizer to evaluate its objectives within a competition weather model, as cross-country speed in clean and contaminated condition on a certification-sized wing, complemented by a continuous stall metric; the designer selects the final design a posteriori from the resulting Pareto front.

Validation runs on TE-flap airfoils produced designs dominating DU 89-134/14 and the AK-X airfoil in all three objectives.
The application to the double-flap NLF configuration of the AK-11 revealed a limitation of the current parametrization: releasing the trailing-edge hinge position and design deflection drives the population towards conventional TE-flap-only designs, presumably because aerodynamically beneficial design variations conflict with the current parametrization and the geometric constraints.
Resolving this conflict is the subject of ongoing work, together with fully converged optimization runs on the double-flap configuration.
\begin{credits}
\subsubsection{\ackname}
The authors would like to acknowledge fruitful discussions with G. Fahland, P. Bonfert, T. Gatzenmeyer, U. Deck, and J. Achleitner.
The authors acknowledge support by the state of Baden-Württemberg through bwHPC.
GLM 5.3 Flash, Claude Opus 5.5 and GPT 6 have been used to improve phrasing, grammar and spelling of this work.

\subsubsection{\discintname}
The authors have no competing interests to declare.
\end{credits}
\bibliographystyle{splncs04}
\bibliography{full_zotero}
\end{document}